# From dietary data to dietary decisions: building reliable agentic AI systems for precision nutrition

*Salvo Danilo Lombardo* [1,2], *Ava Rikkers* [1,3], *Andres Aldana* [4,5], *Tina Eliassi-Rad* [2,6,7], *Frank Hu* [1,8,9], *Giulia Menichetti* [1,2,10,]*

*giulia.menichetti@channing.harvard.edu

[1] Channing Division of Network Medicine, Department of Medicine, Brigham and Women’s Hospital, Harvard Medical School, Boston, MA, 02115, USA
[2] Network Science Institute, Northeastern University, Boston, MA, 02115, USA
[3] D'Amore-McKim School of Business, Northeastern University, Boston, MA, 02115, USA
[4] Católica Biomedical Research Centre (CBR), Católica Medical School, Universidade Católica Portuguesa, Oeiras, Portugal
[5] School of Systems Science and Industrial Engineering, Thomas J. Watson College of Engineering and Applied Science, Binghamton University, State University of New York, Binghamton, NY, USA
[6] Khoury College of Computer Sciences, Northeastern University, Boston, MA, 02115, USA
[7] Santa Fe Institute, NM, 87501, USA
[8] Department of Nutrition, Harvard T.H. Chan, School of Public Health, Boston, MA, 02115, USA
[9] Department of Epidemiology, Harvard T.H. Chan School of Public Health, Boston, MA, 02115, USA
[10] Harvard Data Science Initiative, Harvard University, Boston, MA, 02134, USA

## Abstract

Nutrition is a major and scalable determinant of human health, yet access to sustained, evidence-based dietary guidance remains limited. Meanwhile, digital nutrition platforms now generate increasingly rich dietary, behavioral, and physiological data through food imaging, wearable sensors, continuous glucose monitoring, and self-tracking. These advances create new opportunities for precision nutrition but also expose a fundamental mismatch: granular characterizations of individual exposures and responses are interpreted through nutritional knowledge that remains fragmented and unevenly representative, while some of the richest longitudinal dietary data are held by proprietary commercial platforms. In this evolving ecosystem, artificial intelligence (AI) is accelerating the transition from dietary assessment to personalized recommendation, while emerging agentic systems could further integrate multimodal information, external evidence, and predictive models to support adaptive dietary decision-making. In this Perspective, we examine the data foundations, emerging architectures, and governance challenges of AI-enabled precision nutrition. We argue that trustworthy deployment will require representative data infrastructures, transparent validation, privacy-preserving data-sharing, and regulatory oversight proportional to the decision authority of increasingly adaptive AI systems.

## Introduction

The global rise in obesity and diet-related chronic disease has intensified the need for effective and sustained nutritional care. The World Health Organization (WHO) estimates that more than one billion people live with obesity globally (1), a figure projected to reach 1.9 billion by 2035 (2). Effective management of obesity requires coordinated intervention across dietary, medical, behavioral, and physical-activity domains (3). Dietitians are central to these multidisciplinary teams, translating nutritional science into actionable care plans (4), yet their capacity remains insufficient to meet population-level demand, with roughly one dietitian for every 4,000 individuals in the United States (5, 6). Given current workforce constraints and escalating clinical demand, delivering guideline-concordant nutritional care at population scale remains challenging. This unmet need exists alongside a substantial clinical and economic burden: direct medical costs attributable to obesity in the United States reached $260 billion in 2016 (7), with direct and indirect costs estimated at up to $1.4 trillion annually (8).

Amid this growing demand for sustained nutritional support, digital nutrition has emerged as a rapidly expanding component of digital health. The global diet and nutrition apps market (Figure 1) was valued at $2.14 billion in 2024 and is projected to reach $4.56 billion by 2030 (9), reflecting broad consumer adoption at a time when conventional dietetic services remain unable to provide sustained support at population scale. Nutrition apps have expanded into this unmet need, extending beyond simple calorie tracking by integrating food recognition, conversational AI, wearable biosensors, continuous physiological monitoring, and behavioral coaching. These technologies are beginning to shift nutrition from episodic assessment toward continuous observation and increasingly personalized guidance. At the same time, emerging agentic AI systems — goal-directed systems in which generative models can dynamically coordinate actions across external data sources, predictive models, and computational tools — could extend this transition further by integrating nutrition with physical activity, medication use, sleep, environmental exposures, and other determinants of health.

As nutrition becomes embedded within these broader multimodal health systems, precision nutrition increasingly overlaps with adjacent areas of health AI (10): it shares with precision medicine the goal of tailoring interventions to individual biological characteristics, with digital mental health and consumer fitness platforms a reliance on longitudinal behavioral data and sustained user engagement; and with environmental health the challenge of inferring complex exposures from imperfect measurements. Nutrition nevertheless presents a distinctive combination of constraints. Compared with precision medicine, its evidence base relies more heavily on self-reported or indirectly measured dietary exposures and on fewer large-scale biobanks and population resources (11); dietary effects emerge from interactions among individual biology, the chemical composition of foods, dietary patterns, and social and cultural context; and dietary responses unfold across timescales from acute postprandial effects to longer-term metabolic and microbiome adaptation.

This combination of cross-domain overlap and nutrition-specific constraints makes the scope of precision nutrition important to define explicitly. Here, we use precision nutrition to describe approaches that integrate individual-level dietary, behavioral, physiological, and contextual information to tailor food- and diet-related guidance. For the purpose of this Perspective, systems whose primary function is drug delivery, such as automated insulin delivery, fall outside this scope even when dietary information contributes to their operation. The urgency of defining and governing this space is increasing as conversational AI becomes a routine source of health information (12, 13). As more users seek dietary guidance from LLMs, incomplete, inconsistent, or unevenly representative nutritional knowledge can be reproduced and translated into recommendations at a scale and frequency far beyond traditional clinical or research settings. At the same time, many nutrition applications remain positioned within the wellness rather than medical-device domain. Together, rapid adoption, imperfect evidence bases, and heterogeneous regulatory oversight create a distinct scientific and regulatory landscape for AI-enabled precision nutrition.

In this Perspective, we examine the transition from digital dietary assessment to AI-enabled precision nutrition across the nutritional data lifecycle, from data acquisition and curation to prediction, recommendation, and deployment. We first consider how current nutrition platforms collect and integrate heterogeneous data modalities and to what extent these systems support individualized dietary guidance. We then review the data ecosystems underpinning these applications, focusing on their geographical coverage, accessibility, and potential sources of bias, together with the governance frameworks shaping their use. Finally, we consider the emerging shift from predictive models to agentic nutrition systems, and discuss the scientific, technical, and regulatory conditions required for these technologies to support trustworthy dietary decision-making while complementing the expertise of dietitians and multidisciplinary healthcare teams. We argue that realizing the full potential of AI-enabled precision nutrition will require advances in computational methods together with sustained, coordinated investment in representative data infrastructures, transparent governance, and public-private collaboration capable of keeping pace with increasingly adaptive AI systems while delivering equitable, evidence-based dietary guidance at population scale.

## Part I: From “Food is Medicine” to a digital nutrition infrastructure

## *Nutrition as a scalable health intervention*

Among all preventive and therapeutic interventions available to modern healthcare systems, nutrition occupies a unique position. Dietary exposures influence the risk, progression, and management of many of the most prevalent chronic diseases worldwide, including obesity, type 2 diabetes, cardiovascular disease, chronic kidney disease, and several cancers (14, 15). Because diet is a modifiable exposure encountered repeatedly throughout life, even modest improvements in dietary patterns can translate into substantial population-level health benefits.

This potential has increasingly been recognized through the “Food is Medicine” initiative (16) . In 2023, the Rockefeller Foundation proposed the Food is Medicine Pyramid, a framework describing how nutritional interventions can operate across multiple levels of healthcare and public health systems, from population-wide food policies and healthy eating programs to targeted interventions such as medically tailored meals. Although medically tailored interventions currently reach only a fraction of the population, approximately 6 million individuals in the U.S., modeling studies suggest that broader implementation could yield more than US$13 billion in net health care savings (17). These estimates highlight how nutrition is a core component of disease prevention, management, and healthcare sustainability. Yet the greatest potential of the Food is Medicine paradigm may lie beyond treating existing disease. Applied at population scale, nutrition could shift healthcare from a predominantly reactive mode toward proactive prevention, translating small changes in dietary behavior into substantial gains in population health.

## *The workforce gap in nutritional care*

Despite nutrition’s central role in health, access to evidence-based dietary guidance remains limited. Registered dietitians translate nutritional science into individualized care plans and are integral members of multidisciplinary teams managing obesity, diabetes, cardiovascular disease, gastrointestinal disorders, kidney disease, cancer, and eating disorders (4, 18). However, the global capacity of the dietetics workforce remains insufficient relative to demand. The United States has the largest registered dietitian workforce worldwide (5). In 2025, the US Bureau of Labor Statistics reported approximately 136,000 dietitians and nutritionists actively practicing, corresponding to roughly one dietitian for every 4,000 individuals. By comparison, the physician-to-population ratio is approximately one physician for every 320 individuals (6). Workforce shortages are even more pronounced globally. Only 18% of countries meet the World Health Organization’s recommended threshold of 10 registered dietitians per 100,000 individuals (19). The International Confederation of Dietetic Associations estimated approximately 585,000 registered dietitians worldwide, yet access is distributed unevenly across regions, with major disparities in dietetics training capacity and substantial staffing shortages in underserved settings, particularly across parts of Africa (20, 21). These workforce limitations translate into restricted and unequal access to nutritional care, including under-referral in clinical settings (22–24), long waiting times (25), high out-of-pocket costs, and geographic constraints, further amplifying pre-existing health disparities and increasing dropout rates (26).

## *The limits of episodic nutritional care*

Limited workforce capacity is just one aspect of the challenge; nutritional care is further limited by its episodic delivery model. Standard initial dietitian consultations range from 30 to 60 minutes in duration, with follow-up appointments typically lasting approximately 15 minutes (27, 28). Yet effective dietary behavior change often requires substantially more frequent and sustained support. The American Diabetes Association recommends up to sixteen nutrition counseling sessions, each 45 to 90 minutes, within the first six months of treatment, while the Academy of Nutrition and Dietetics advises weekly or biweekly visits during early dietary intervention (29). Delivering this level of support broadly is difficult under existing workforce constraints.

Moreover, dietary behavior is shaped by a complex interplay of biological, psychological, and social factors. Effective interventions require continuous reinforcement, feedback, and adaptation between clinical encounters. This need for continuity is particularly relevant to precision nutrition, where the objective goes beyond selecting a dietary intervention once to repeatedly assessing exposure, adherence, and individual response, and adapting recommendations as physiological, clinical, and behavioral conditions change.

The clinical value of dietary intervention is well supported by real-world observations. Individuals receiving dietitian support are more likely to achieve at least 5% body weight loss within the first year of treatment (30), and the embedding of dietitians at the center of multidisciplinary care networks reduces hospitalization rates and medication costs (31). The resulting challenge is how to extend evidence-based nutritional assessment and support between professional encounters without replacing the clinical judgement, behavioral expertise, and multidisciplinary coordination required for complex care.

### *Toward a digital nutrition infrastructure*

Digital nutrition provides a potential infrastructure for addressing this gap. Unlike episodic consultations, digital systems can provide continuous monitoring, behavioral support, dietary tracking, and personalized feedback at a frequency that would be difficult to achieve through conventional healthcare delivery alone. Artificial intelligence further expands this potential. AI-enabled systems can automate routine dietary assessment, integrate information from multiple health domains, and generate individualized recommendations based on continuously updated data streams (Figure 2). Importantly, this infrastructure is already beginning to emerge through a diverse ecosystem of digital platforms spanning telenutrition and personalized meal planning, food and nutrient tracking, AI-assisted dietary assessment, microbiome- and biomarker-informed personalization, grocery delivery and healthy-food incentives, and referral to community and social-care resources (16).

In principle, such systems could extend the reach of dietitians, improve adherence through regular engagement, and facilitate the integration of nutritional care with broader clinical management. Early evidence from telehealth and digitally delivered culinary medicine programs suggests that coordinated digital approaches can improve access while maintaining meaningful clinical engagement (32).

Importantly, these technologies are intended to augment dietitians’ capacity, not to replace them (33). Nutrition remains inherently multidisciplinary, requiring clinical judgment, behavioral expertise, cultural awareness, and patient-centered communication. Consistent with this view, studies conducted among practicing dietitians indicate both interest in and skepticism toward AI-based tools, highlighting the need for professional training, transparent evaluation frameworks, and careful implementation strategies (34, 35). Recent professional guidance similarly emphasizes the need to equip nutrition practitioners with the knowledge and skills required to critically evaluate the capabilities and limitations of AI-based systems (36).

AI should therefore be viewed as an enabling layer within a broader nutritional-care ecosystem: one that could make dietary observation, assessment, and support more continuous and scalable while preserving human oversight when professional judgment is required. This emerging digital infrastructure creates the conditions for a more adaptive model of nutritional care. However, whether it can also support reliable precision nutrition depends on what these systems can observe, how those observations are translated into nutritional knowledge, and the quality and representativeness of the data underlying that process.

# Part II: The emergence of AI nutrition ecosystems

## *From food tracking to multimodal nutrition systems*

Early nutrition applications functioned primarily as digital food diaries, requiring users to manually record dietary intake and compare their consumption against predefined nutritional targets. Contemporary platforms have evolved far beyond this role. Modern nutrition applications operate as multimodal AI ecosystems that integrate diverse sources of dietary, behavioral, environmental, and physiological information to generate personalized recommendations. Their architecture often links three distinct functions: observing dietary exposures, translating those observations into nutritional and physiological representations, and using those representations to generate guidance.

A computer vision model, such as a convolutional neural network (CNN), can infer food items and portion sizes from images (37). A multimodal large language model (LLM) supports conversational interfaces, dietary coaching, and natural-language interactions. Food composition databases provide nutrient reference values, while grocery inventories and purchasing records offer information on food availability and consumer behavior. More sophisticated systems include longitudinal measurements from glucose monitors, activity trackers, sleep sensors, and other wearable data (38).

The result is a multimodal system whose collective capability exceeds what any single data source could support, but whose reliability is also constrained by every layer of the inference process. Errors or biases introduced in food identification, portion estimation, nutrient composition, physiological measurement, or model prediction can accumulate across the sequence of processes linking individual-level observations and reference data to a user-facing recommendation (Figure 3).

Current systems remain largely modular: different models perform food recognition, nutrient estimation, physiological prediction, or conversational interaction, while the logic connecting these components is typically predefined. A detailed overview of the architectures governing these modules was recently presented in (39). Here, we briefly focus on two key components that illustrate how AI is reshaping this ecosystem: the visual recognition layer, which converts food images into structured dietary information, and the language layer, which increasingly mediates how users interpret and receive nutritional and health information.

## *The visual recognition layer: from food images to dietary data*

Food recognition systems allow users to estimate dietary intake from photographs rather than manual logging, reducing the reporting burden and improving usability. Many systems rely on general-purpose computer-vision architectures such as ResNet50 (40) and EfficientNet B0 (41), which are then fine-tuned for food classification and dietary assessment (42, 43). However, their performance depends strongly on the foods and cuisines represented in the training data. Models trained on datasets dominated by Western food imagery can perform less reliably on dishes from other culinary traditions (43, 44).

Additionally, food identification alone does not resolve the inherent difficulty of accurately estimating portion size from single 2D images (45, 46). Mixed dishes, hidden ingredients, preparation methods, and visually similar foods introduce further uncertainty when an image must be mapped to a specific entry in a food-composition database. While some AI-assisted food apps have been further refined and validated to address these limitations (47), inaccuracies at this stage can propagate through the pipeline and directly affect the accuracy of the dietary representation available to subsequent system components.

### *The language layer: LLMs*

Alongside visual recognition, LLMs have become an increasingly prominent component of commercial nutrition platforms, powering dietary chatbots, coaching interfaces, and conversational recommendation features. Unlike structured nutritional databases or task-specific predictive models, general-purpose LLMs such as GPT, Gemini, Claude, and LLaMA learned broad statistical representations from large, heterogeneous corpora and generate responses through natural-language patterns (48). This flexibility makes them attractive interfaces for nutrition applications, but it also means that nutritional knowledge is not necessarily retrieved from an explicit, traceable evidence source.

Despite several successes in clinical settings (49), evidence for their reliability in nutrition remains mixed. A systematic comparison of 928 diet-related questions found low response similarity between ChatGPT and registered dietitians, although this difference was partly driven by the chatbot’s tendency toward longer, less targeted answers (50). Performance on registered dietitian licensing examinations varies considerably across models and prompting strategies (51). When ChatGPT, Gemini, and Claude were evaluated on their ability to estimate nutritional content from food images, all three systematically underestimated energy content, with errors increasing with portion size (52). On sports nutrition knowledge, accuracy ranged from 74% for Gemini 1.5 Pro to 31% for Claude Pro under simple prompting conditions, with low-quality cited evidence for all models (53).

Cultural default bias presents a further structural concern: both ChatGPT and Gemini defaulted to American food choices (54), illustrating how general-purpose models can reproduce culturally specific defaults from their training corpora, potentially limiting the relevance of AI-generated dietary guidance for non-Western populations. More broadly, limited transparency regarding training corpora and model construction makes it difficult to determine which populations, dietary patterns, and sources of nutritional evidence shape a model’s responses. One mechanism for improving transparency is the use of model cards (55), structured documentation describing a model’s intended use, limitations, and performance across relevant demographic, cultural, or phenotypic groups. Model cards could make systematic performance disparities more visible and help determine whether a model has been adequately evaluated for a given population or dietary context.

Taken together, computer vision models and LLMs represent complementary components of a broader nutrition AI ecosystem. Computer vision transforms observed meals into structured dietary representations, whereas LLMs increasingly mediate how those representations, together with other health information, are translated into user-facing guidance. The performance of both layers ultimately depends on the data and knowledge resources available to train, ground, and evaluate them. Understanding the coverage, accessibility, and representativeness of this underlying nutritional data ecosystem is therefore essential for assessing whether AI-enabled precision nutrition can be reliable and equitable.

## Part III: The data foundations of AI nutrition systems

The reliability of an AI nutrition system ultimately depends on the quality, diversity, and representativeness of the data that support its development and use. Across the nutrition AI ecosystem, data serve several distinct functions: they train models to recognize foods or associate dietary exposures with health outcomes, provide reference information used to characterize foods and nutrients, and increasingly supply longitudinal observations of individual behavior and physiology. The distinction matters because limitations in each layer affect the system differently: biased training data skew the model’s learned associations, while gaps in reference databases produce silent errors at the point of use.

Importantly, these limitations are not created by AI. They reflect long-standing structural challenges in nutritional science. AI can, however, amplify their consequences by learning from uneven evidence bases and translating that evidence into predictions and recommendations at scale. As nutritional decision-making becomes increasingly automated, gaps that once constrained research can become embedded directly into the guidance delivered to individuals.

Understanding the structure, coverage, and limitations of these data systems is essential for evaluating the reliability of AI nutrition systems that draw on them. To help readers in this process, we describe each data type, highlighting its accessibility, geographic representation, and potential biases (Figure 4). Further investigation is also available through our interactive app (https://www.grocerydb.net/nutrition-data-ecosystem).

### *From images to food: food image databases*

Image-based food recognition provides one route for converting everyday dietary exposures into machine-readable data. The Food-101 dataset, published in 2014, became a widely used benchmark for food image classification (56), followed by datasets such as UECFOOD-100 (57) and UECFOOD-256 (58) in Japan, VIREO Food-172 in China (59), and ISIA Food-500, which expanded coverage across Asian, European, and African cuisines (60). Yet these datasets are predominantly generated by internet scraping of food photography platforms, restaurant review sites, recipe blogs, and social media, systematically favoring foods, cuisines, and eating contexts that are highly represented on digital platforms.

### *From food to health associations: dietary surveys*

Dietary surveys provide the epidemiological foundation for linking food consumption to health outcomes and informing personalized recommendations. Large national programs, including NHANES in the United States, NDNS in the United Kingdom (61), KNHANES in South Korea (62), and CHNS in China (63), provide valuable population-level data, while the FAO/WHO Global Individual Food Consumption Data Tool (GIFT) seeks to harmonize data across countries. Yet global coverage remains highly uneven: a 2024 systematic review identified only 41 national nutrition surveys across 37 countries, with none in Africa, and South and Southeast Asia remaining similarly underrepresented, with only 8 surveys conducted at regular intervals (64). Moreover, dietary questionnaires are vulnerable to recall and social desirability biases, while participation biases can further distort population estimates (65–67). These limitations are particularly consequential for precision nutrition because models developed from population-level associations may ultimately be applied to individuals whose dietary environments, cultural practices, or biological characteristics were poorly represented in the source populations.

### *From food to its components: food composition tables*

While survey data link food consumption or dietary patterns to specific health outcomes, they cannot, on their own, fully characterize nutrients and food components present in each food, which is important for estimating an individual’s daily nutrient intake and providing targeted dietary advice. This information derives mainly from national food composition databases used as “lookup tables” that AI nutrition systems use to convert reported food intake into nutrient estimates. These tables are often treated as precise and complete representations of food chemistry relevant to human health. In reality, they quantify only a small fraction of the hundreds of thousands of compounds present in foods, the so-called nutritional dark matter of food, missing chemicals known to modulate the gut microbiome or interfere with drugs (68–71). Many countries maintain their own national food composition tables, each reflecting foods, preparation methods, and portion norms of its originating food culture, as well as methods for measuring or inferring nutritional values. Initiatives such as EuroFIR, the European Food Information Resource, have sought to harmonize food composition tables across countries, but access remains restricted and cross-national integration is still incomplete.

Furthermore, food composition data relevant to consumers using dietary apps are often incomplete or inconsistently structured. Real-world branded food products, such as those found in grocery stores, are typically described using tabular nutrition facts and textual ingredient lists. These formats differ markedly from the model foods used in epidemiological research and predominantly represented in national food composition databases, which often provide broader nutrient profiles but represent composite averages and may lack ingredient specificity, brand-level variation, and real-market granularity. This disconnect creates a major portability gap between public health tools developed in controlled research settings and their use in real consumer environments (72).

### *From data gaps to limited generalizability*

The gaps described above are not uniformly distributed across populations and geographies. They are disproportionately concentrated in low-income, non-Western, digitally excluded communities, precisely those that would benefit most from accessible, scalable dietary support. AI systems developed primarily from data representing high-income, Western, and digitally engaged populations may therefore perform less reliably when applied to different food environments, cultural contexts, or population groups. A user in rural sub-Saharan Africa, South Asia, or an ethnic minority community within a high-income country who queries an AI nutrition platform may receive recommendations that are nutritionally miscalibrated, culturally inappropriate, or simply inapplicable to the foods available in their environment. The gaps documented throughout this section are methodological limitations that constrain generalizability and can have structural consequences when AI systems are deployed across populations and food environments that remain poorly represented in the underlying evidence base (73). Addressing them requires broader, more representative data collection and annotation (74), together with explicit evaluation of model performance across populations, cuisines, and food environments.

### *Commercial opacity and the limits of independent scrutiny*

A second structural challenge concerns access to and independent evaluation of commercial data, models, and validation procedures. Commercial nutrition apps do not publish their AI architectures, disclose their training data, or submit their models for independent clinical validation before deployment (75). What researchers and the public know comes from public communications and product announcements. Yet these platforms increasingly accumulate data at a scale and temporal resolution rarely available in public research. For example, MyFitnessPal has accumulated dietary records from a user base of approximately 220 million over nearly two decades; Noom combines dietary information with behavioral and psychological data, and, through Noom Med, pharmaceutical data; Signos integrates continuous glucose monitoring with proprietary models of individual responses to food, activity, sleep, and stress; and ZOE combines large-scale dietary and microbiome data with a scientific foundation derived from the PREDICT studies (76–78). Research availability varies substantially across platforms. ZOE, for example, allows researchers to submit requests for access to ZOE-held study data subject to review. Across the sector, however, access to commercial datasets, proprietary recommendation models, and validation procedures remains uneven, limiting independent evaluation of many AI-enabled nutrition platforms (77).

The structural consequence of this opacity is straightforward: a scientist seeking to audit MyFitnessPal’s food recognition model for demographic bias, or to verify Signos’s metabolic predictions against a diverse clinical population, has no legal mechanism to compel access to the data needed to answer those questions (75).

Importantly, the same commercial scale that creates these accountability gaps also represents an extraordinary scientific opportunity. Public nutrition datasets remain fragmented, geographically uneven, and chronically underfunded, whereas commercial platforms collect some of the largest and most temporally dense longitudinal records of dietary behavior ever assembled. Commercialization can therefore accelerate the translation and scaling of AI-enabled precision nutrition, but rapid adoption may outpace evidence of clinical utility without rigorous validation and continued assessment across populations and settings. The challenge therefore extends beyond the limitations and biases of available nutritional data to a growing mismatch between where high-resolution data are generated and whether they can be independently studied. Addressing this gap will require stronger partnerships between academia and industry to ensure that AI-enabled tools undergo rigorous validation, transparent evaluation, and continued assessment in real-world settings. Such partnerships could help reconcile commercial interests, individual privacy, and public-health value while enabling privately held resources to contribute to transparent, auditable, and scientifically useful nutritional infrastructure.

## Part IV: Governing AI nutrition systems

The same questions of transparency and accountability acquire formal regulatory consequences when nutrition platforms generate health-relevant predictions and recommendations. Existing legal frameworks determine which systems require validation, regulatory review, post-deployment monitoring, or other forms of oversight, and what evidence regulators are entitled to examine. Nutrition apps sit at the intersection of legal frameworks originally designed for hospitals, insurance companies, medical devices, and consumer products, leaving important functions unevenly regulated (Figure 5). As these applications move from tracking diet to generating individualized predictions and recommendations, regulatory status turns on the system’s intended use, the population it serves, the nature of its software functions, and the degree of authority it exercises over health-relevant decisions. Understanding these boundaries requires examining how existing legislation distinguishes general wellness tools from software intended to support the prevention, diagnosis, or management of disease.

### *The U.S. federal framework*

The Food, Drug, and Cosmetic Act of 1938 (the FD&C Act) defines a medical device as “any instrument, machine, or software intended for use in the diagnosis of disease, or the cure, mitigation, treatment, or prevention of disease” (79). Under that definition, a nutrition application generating personalized dietary recommendations for a user with Type 2 diabetes could qualify as a medical device subject to pre-market review, clinical validation, and FDA approval. The 21st Century Cures Act subsequently clarified important boundaries for health software: Section 520(o)(1)(B) excludes software intended for “maintaining or encouraging a healthy lifestyle, and that is unrelated to the diagnosis, cure, mitigation, prevention, or treatment of a disease or condition” (80).

The FDA’s 2026 guidance further distinguishes low-risk general-wellness software from software functions that meet the definition of a medical device, while its clinical decision-support guidance clarifies how the intended users and the nature of the decision being supported affect regulatory treatment (81). The regulatory boundary is therefore defined by the target use of the information generated, not by the presence of an LLM, a wearable, or other architectures.

Many consumer nutrition applications can consequently operate outside pre-market medical-device review when their intended use remains within general wellness, even as their functionality becomes increasingly sophisticated. This flexibility may be appropriate for low-risk applications, such as food logging and general healthy-eating guidance, but greater regulatory scrutiny is warranted as wellness-oriented applications integrate biomarkers, physiological sensors, or generative models to provide disease-specific or therapeutic nutrition recommendations, where evidence of safety, effectiveness, transparency, and appropriate human oversight becomes increasingly important.

No law requires an LLM-based nutrition recommendation to be accurate, clinically validated, or even demonstrably helpful. A study evaluating ChatGPT across 56 diet plans generated for individuals with 14 different food allergens found that, despite generally producing balanced plans, the AI produced unsafe recommendations for at least one allergen category (82). No regulatory body intervened; no enforcement followed.

Post-deployment changes create a separate source of risk. When the National Eating Disorders Association (NEDA) launched an AI chatbot designed to support individuals with eating disorders, an undisclosed platform update caused the system to begin generating recommendations for restrictive diet and exercise behaviors directly contrary to evidence-based treatment protocols (83). NEDA subsequently removed the chatbot, but no regulatory body had pre-market authority to prevent the harm. The episode shows how the risk profile of AI software can change after deployment as models, prompts, data sources, or recommendation logic are modified. Regulatory oversight must therefore extend across the software lifecycle, with mechanisms to detect, evaluate, and govern changes that materially alter system behavior.

### *The Health Insurance Portability and Accountability Act*

The Health Insurance Portability and Accountability Act (HIPAA) is the foundational U.S. health privacy law that protects health data held by covered entities, including hospitals, insurers, and licensed providers. Most consumers assume it governs their health data, but it does not apply here. A commercial nutrition app can store dietary logs, glucose trajectories, microbiome profiles, and behavioral coaching data without any HIPAA obligation. Many applications still claim to be HIPAA-compliant in their marketing materials, but for non-covered entities, this designation is legally meaningless.

The consequences are real: in 2018, 150 million MyFitnessPal accounts were compromised in a data breach discovered not by the company but by external security researchers, with users notified four weeks after discovery. The scale of the breach illustrates the volume and sensitivity of health-adjacent information consumer platforms accumulate.

The Federal Trade Commission (FTC) can act against unfair or deceptive commercial practices but has no general pre-market role comparable to the FDA’s regulation of medical devices. Its 2024 update to the Health Breach Notification Rule, which requires apps to notify consumers when their health data is shared, even unintentionally, with advertisers, represents meaningful progress. It establishes that undisclosed health data shared with advertising partners without user consent constitutes a breach, thereby further protecting consumer data. Yet privacy and breach notification remain distinct from validating the scientific accuracy or safety of the recommendations these systems generate.

### *The geography of AI nutrition governance*

In the absence of a comprehensive federal consumer health privacy law, regulatory protection in the United States has become a function of geography, with states adopting different protections for consumer health data. Examples include Washington State’s My Health My Data Act (2023), California’s Privacy Rights Act (2023), and California’s Delete Act (2023). The practical result is that users of the same nutrition platform may have different rights and remedies depending on where they live.

International differences are just as evident (Figure 6), but Europe is working toward a more unified policy approach. Two frameworks are particularly relevant: the General Data Protection Regulation (GDPR) and the EU AI Act. The General Data Protection Regulation (GDPR), in force since 2018, treats dietary and nutritional data linked to health conditions as special category personal data, requiring explicit opt-in consent from every user before it can be collected or processed, with violations carrying fines of up to 20 million euros or 4% of the company’s global annual turnover (84).

The EU AI Act (2024) governs how AI systems are built, deployed, and monitored for users in the European Union, applying its risk-based framework to nutrition AI systems regardless of their country of origin (85). This is the most comprehensive AI legislation in the world and is still new, but other countries, like Brazil with its AI Bill (2024), already emulate this approach (86). China’s Personal Information Protection Law (2021) mandates separate explicit consent for sensitive health data and requires companies to register recommendation algorithms with the government (87).

### *Governing models, software, and decisions*

These regulatory frameworks address different components of an increasingly integrated system: personal data, predictive models, software functions, commercial practices, and health-related decisions. Their convergence poses a specific challenge for precision nutrition. A calorie tracker, an LLM providing general dietary information, and an adaptive system that integrates clinical history, medications, glucose measurements, and prior responses to modify an individual’s diet may share underlying technologies yet carry very different levels of risk and decision authority. Regulatory oversight should reflect these differences. Requirements for validation, traceability, post-deployment monitoring, and human review should increase as systems move from information provision to prediction, recommendation, and autonomous action. For emerging agentic nutrition systems, regulation must address the data and models they use, the software functions they implement, and the decisions they are authorized to make.

## Part V: From predictive models to agentic precision nutrition

### *The evolution of nutritional AI*

Most current nutrition applications remain modular and reactive: they perform predefined predictive or generative functions but do not dynamically plan, select tools, and adapt actions in pursuit of an explicit goal. Agentic AI introduces a different computational paradigm. Here, we define an AI agent as a goal-directed system in which a generative model dynamically selects actions, invokes external tools or models, incorporates the resulting observations into its state, and determines subsequent actions until a predefined goal, stopping criterion, or need for human intervention is reached. The defining feature is delegating part of the decision-making workflow to the AI system. Applied to precision nutrition, this could shift AI from producing isolated predictions or recommendations toward coordinating the sequence of observations, evidence, models, and decisions required to support an individual health objective.

The coordinating component of such a system would most naturally be an LLM, or a multimodal generative model when direct interaction with images and other modalities is required. Its role would be orchestration: interpreting the individual’s goals and current context, selecting appropriate computational tools, integrating their outputs, and determining the next step in the decision process. These tools can be broadly grouped into observation tools, which characterize diet and physiology; knowledge tools, which provide nutritional, clinical, and pharmacological information; and predictive and decision tools, which estimate individual responses, compare candidate interventions, and enforce clinical or nutritional constraints. Retrieval-augmented generation (RAG) can ground the orchestrator in predefined, curated external resources such as food-composition databases, dietary guidelines, clinical evidence, and scientific literature, providing an explicit, traceable evidence base for recommendations rather than relying solely on information encoded in the generative model. This capacity to connect generative models to curated, domain-specific knowledge has contributed to the increasing adoption of RAG-based architectures in dietary AI applications in recent years (Figure 1).

This architecture also makes the quality of those external resources more consequential. Long-standing gaps, inconsistencies, and population biases in food-composition databases and other nutritional knowledge sources can be repeatedly retrieved and incorporated into decisions across users and over time. RAG can make the provenance of nutritional knowledge explicit, but it cannot compensate for deficiencies in the resources being retrieved; in an agentic system, repeated reliance on those resources can operationalize existing weaknesses at scale. Improving and harmonizing existing nutritional data sources remains essential (88), but trustworthy agentic systems will also require stronger foundational methods for reasoning when those data are incomplete. This includes principled approaches to imputing missing food-composition values (89) and identifying universal principles and generalizable regularities in nutrient concentrations that can constrain and evaluate inferred values (90). Such advances would provide a more consistent scientific basis for evaluating retrieved or inferred information, while allowing uncertainty to remain explicit rather than being hidden by apparently precise estimates.

Trustworthiness depends on separating orchestration from scientific and clinical computation. The specialized tools invoked by the orchestrator should be independently validated for their intended functions, while the agent should preserve the provenance and uncertainty of the evidence and model outputs it combines. Explicit safety constraints should govern clinically consequential factors such as allergies, contraindications, and drug–food interactions. When information is insufficient or clinical risk is high, the system should be able to request additional information, abstain from recommending an intervention, or escalate the decision to a dietitian or clinician.

This architecture also creates the possibility of a closed feedback loop. Rather than treating personalized nutrition as a one-time mapping from an individual profile to a dietary plan, an agent could update its representation of the individual as new information becomes available. Observed outcomes would inform subsequent recommendations, allowing guidance to adapt to changes in both the individual and their environment. However, such adaptation is not inherently safe, and feedback loops can generate undesirable or even harmful outcomes (91). In particular, when predictions influence the behavior or state of the system being predicted, the resulting outcomes may differ systematically from those on which the original predictions were calibrated. Recent approaches such as performative stability address this challenge by calibrating predictions not solely against historical outcomes, but against the outcomes that emerge after acting on those predictions (92). Adaptation in this sense does not require autonomous retraining of the underlying models; it can arise from updating the system’s state, incorporating new observations, and repeatedly applying validated models to the evolving context, while explicitly accounting for the consequences of the system’s own interventions

Adaptive feedback loops can operate within a single orchestrating agent or, for more complex problems, across multiple specialized agents coordinating different aspects of the decision process. In the latter setting, adaptation can also emerge from the interactions among agents themselves.

As multiple agents interact, they are not necessarily static entities but can adapt over time and acquire distinct roles (93, 94) and identities (95), emulating some of the network dynamics of real-world societies (96, 97). This raises new research questions about how humans and AI agents interact, collaborate, and coevolve within increasingly complex sociotechnical systems (98, 99). The potential applications of these agentic systems might extend beyond nutrition, providing a way to track and integrate multiple facets of the personal exposome. Environmental exposures, socioeconomic factors, food availability, medication use, physical activity, sleep behavior, and psychosocial determinants are interconnected in shaping an individual’s health. Nutrition could therefore become one actionable component of a broader adaptive health system in which dietary recommendations respond to changes in biological, behavioral, clinical, and environmental context.

## *Building a trustworthy dietary agent*

The transition from prediction to action changes the consequence of error. In a conventional predictive system, an error may affect a single estimate or recommendation. In an agentic system, the same error can influence subsequent tool calls, model outputs, and decisions, with a single mistake potentially propagating through the system and amplifying across actions (100, 101). An erroneous food identification, for example, can alter nutrient estimates, affect a predicted response, change the intervention selected by the agent, and subsequently influence the observations used to guide the next recommendation. This coupling between components means that reliability becomes an emergent property of the full decision process, rather than a characteristic that can be inferred from the performance of individual modules in isolation.

Adaptive systems also require a different validation model. Performance at deployment cannot establish that a system will remain reliable as models, prompts, data sources, or user populations change. Traceability should allow recommendations to be linked to the evidence, computational tools, and intermediate decisions that produced them. Post-deployment monitoring should evaluate performance drift, demographic disparities, emerging failure modes, and changes in system behavior. The level of human oversight should reflect decision authority: low-risk and well-supported guidance may permit greater automation, whereas clinically consequential or poorly supported decisions should trigger abstention or professional review. These requirements operationalize the governance principle developed above: greater decision authority demands stronger validation, monitoring, and human oversight.

The public–private data asymmetry described above also constrains the development and evaluation of these systems. Nutrition research produces substantial scientific output relative to its funding base (11), while much of the richest longitudinal data on food consumption, behavior, and physiological response are generated within commercial platforms. If Food is truly Medicine, the data generated across the food systems have corresponding public-health value. Realizing that value requires mechanisms that enable scientifically meaningful use of these resources while protecting user privacy and legitimate commercial interests (102).

Federated learning offers a possible mechanism. Models can be trained on decentralized datasets without requiring participating institutions to pool raw individual-level records (103, 104), an approach already explored in medical imaging and genomics (105). In nutrition, federated approaches could enable models to learn from complementary commercial and research datasets while each organization retains local control of its data. They are not a complete solution: differences in data definitions, population composition, model architecture, privacy protection, and incentives still require explicit governance. Their broader contribution is showing that scientific collaboration and commercial data stewardship can succeed without centralizing every underlying dataset. Public–private frameworks should create incentives for participation, independent validation, and shared evaluation across populations while preserving appropriate control over proprietary resources.

Three complementary strategies could help align commercial incentives with the scientific requirements of trustworthy nutrition AI. First, regulatory bodies could require higher-risk AI nutrition systems to demonstrate robust performance across demographic groups and food environments before deployment. Such requirements would create a practical incentive for companies to participate in federated or other privacy-preserving multi-dataset evaluations that generate evidence beyond their own user populations. Second, federated research could be structured as a genuine exchange: companies contributing to a shared network could receive aggregated population-level insights and demographic performance benchmarks that no individual platform could generate from its own data alone. Third, independent validation could become a competitive asset. As users become more attentive to how health data are used and how AI recommendations are generated, platforms that participate in transparent, independently evaluated research frameworks could distinguish themselves from competitors that remain opaque.

These mechanisms do not require companies to sacrifice their commercial interests. A sustainable model of public–private collaboration should make scientific credibility, external validation, and broader population coverage commercially valuable. The alignment between scientific progress and commercial advantage is therefore the foundation on which a workable solution must be built.

The potential of AI-enabled nutrition systems to deliver personalized, adaptive nutritional guidance is real (39). The ability to move from dietary recommendations derived from population-level averages to dynamic, individual-level guidance informed by longitudinal dietary, behavioral, and physiological data represents a major opportunity for preventive medicine. Agentic AI could extend this transition further by coordinating multimodal evidence, predictive models, and adaptive decision-making around individual health goals. Yet that potential is not self-executing. As this Perspective has argued, the reliability of AI nutrition systems depends on the quality, representativeness, and accessibility of the data and models they rely on, and on the safeguards governing how these resources are translated into recommendations and actions. Closing the gap between what AI nutrition systems promise and what they can currently deliver equitably requires coordinated action across four domains: expanding and diversifying global nutritional data infrastructures with high-quality and representative data; requiring rigorous, population-specific pre-deployment validation and continuous post-deployment performance monitoring of commercial AI systems; establishing governed data-sharing architectures that align scientific and commercial incentives; and ensuring that the practitioners who will implement these tools are equipped and willing to do so. As AI systems acquire greater capacity to adapt recommendations and exercise decision authority, these requirements become more consequential. Greater computational autonomy should not lower the evidentiary standard: AI-generated dietary recommendations must remain grounded in established nutrition science and evidence-based dietary guidance. The field is moving at market speed. The governance architecture required to make it safe, equitable, and scientifically credible must be constructed with equivalent urgency.

## Acknowledgments

G.M. is supported by NIH/NHLBI K25HL173665, Rockefeller Foundation FO-Grant-0050577 Award, NIH/NINR R21NR022270, AHA 24MERIT1185447, and ADA 1-26-ACE-0899.

# Figures

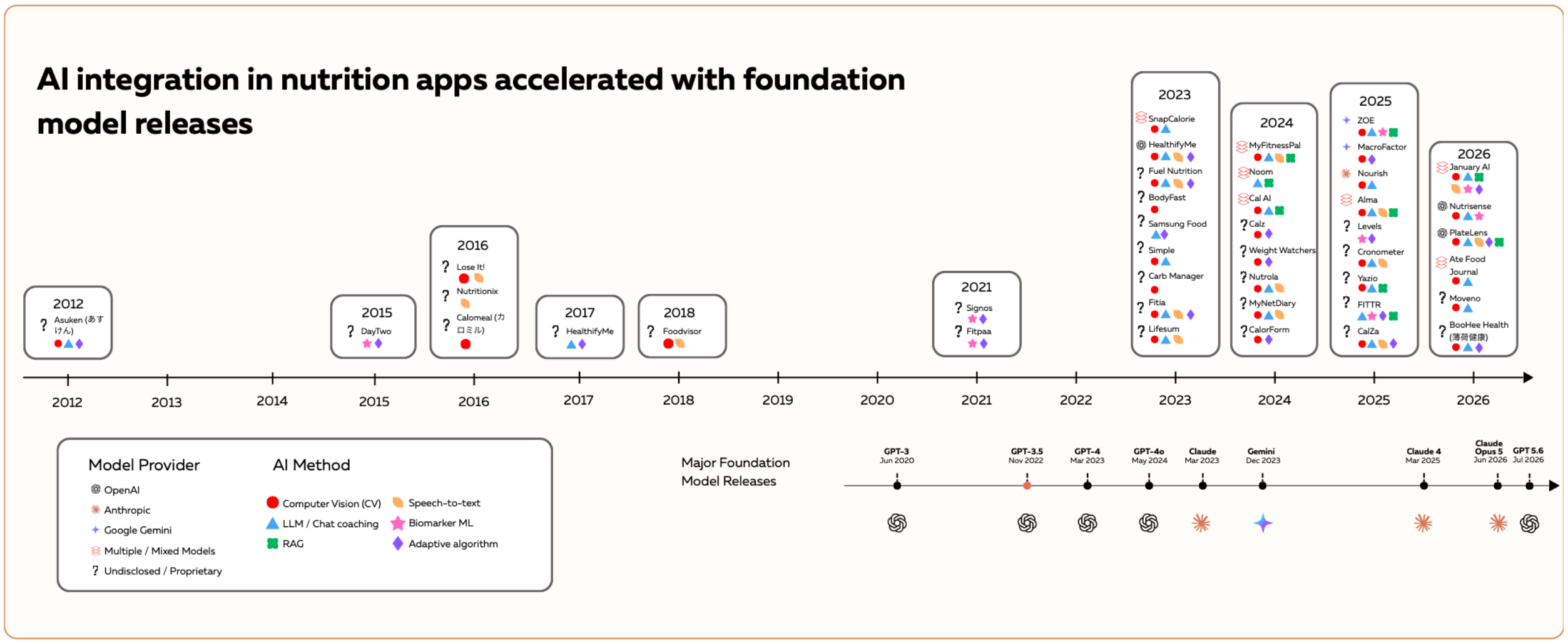

**Figure 1 | Timeline of AI-enabled dietary applications.** Timeline showing the emergence of dietary applications integrating artificial intelligence capabilities, from early food recognition using computer vision to chat-based coaching powered by large language models (LLMs), speech-to-text interfaces, biomarker-driven machine learning models and adaptive personalization. The recent transition towards agentic AI, enabled by retrieval-augmented generation (RAG) and increasingly advanced foundation models, is highlighted. Dates indicate the introduction of AI capabilities, and their latest updates, within each application and do not necessarily correspond to the initial release of the application. For example, MyFitnessPal was introduced in 2005 but began incorporating AI capabilities in 2024. The figure illustrates major technological milestones and current development trends rather than providing an exhaustive overview of all available applications.

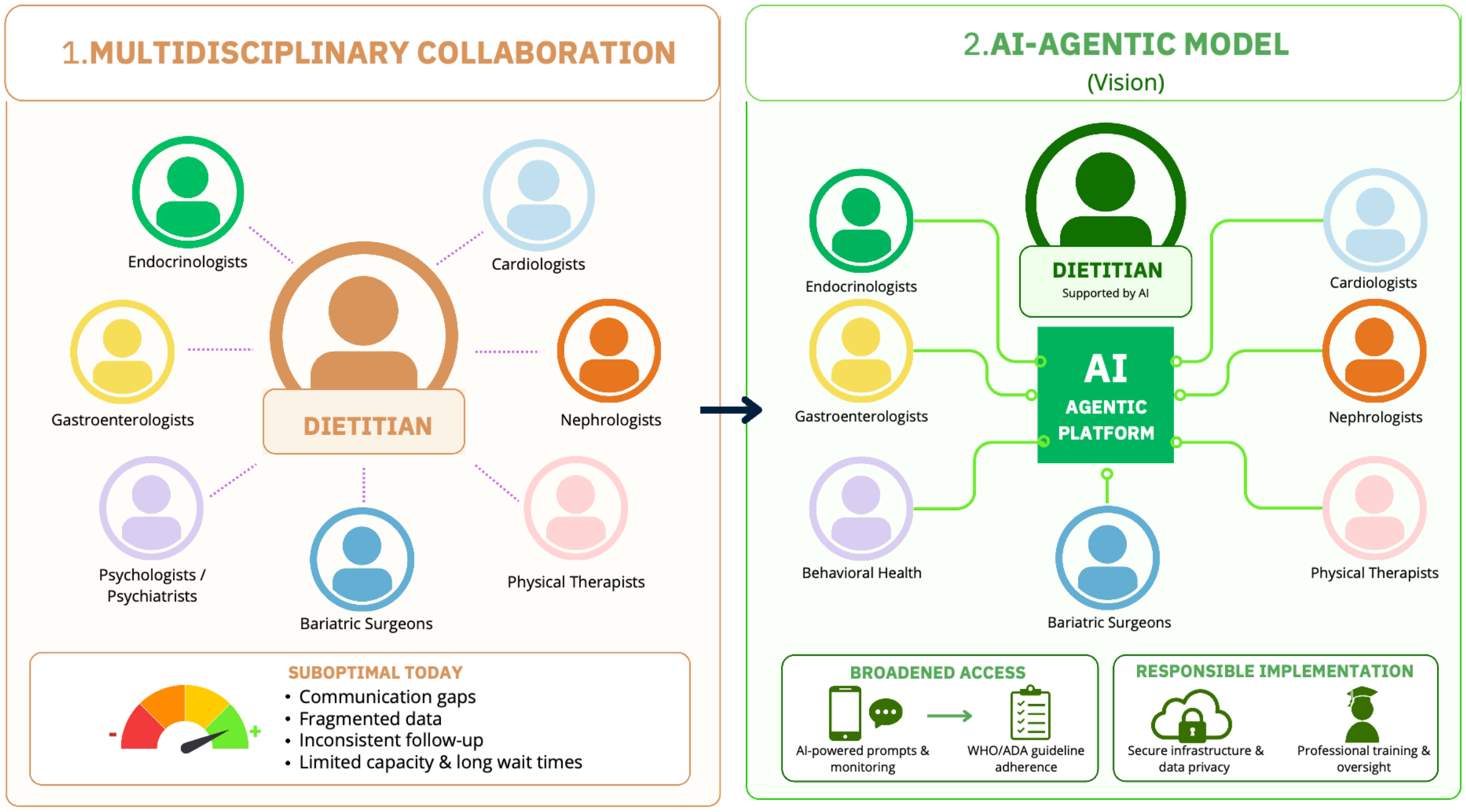

**Figure 2 | AI-supported dietitians within multidisciplinary healthcare.** Dietitians occupy a central role in nutritional care, coordinating with multiple healthcare professionals, including endocrinologists, cardiologists, gastroenterologists, nephrologists, oncologists, psychologists and psychiatrists, physical therapists, and bariatric surgeons. However, the increasing demand for nutritional care continues to outpace the available workforce, contributing to delayed access, long waiting times, fragmented communication, and inconsistent follow-up. AI-supported dietitians can integrate multimodal patient data—including electronic health records (EHRs), laboratory results, wearable devices, food logs, mobile applications, and other digital health sources—to support care coordination across specialties, enable more timely and personalized dietary guidance, and provide near real-time patient feedback. These capabilities have the potential to improve continuity of care while reducing avoidable hospitalizations and healthcare costs.

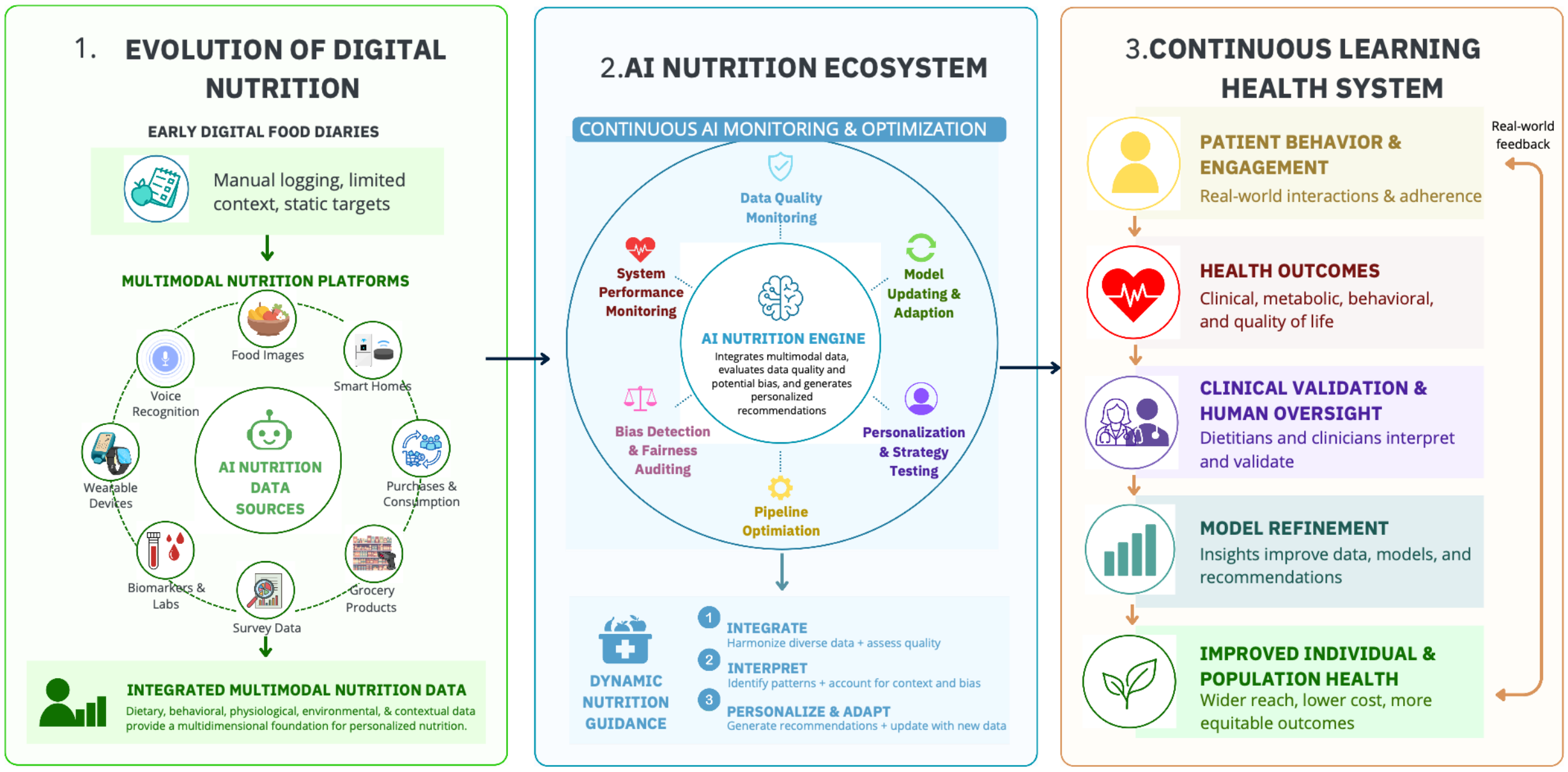

**Figure 3 | From AI-assisted dietary tracking to agentic nutrition ecosystems.** Conventional dietary applications primarily rely on active food logging, whereas AI-enabled platforms can integrate multimodal information describing an individual's nutritional and health status, including dietary records, sleep patterns, wearable sensor data, environmental exposures, biomarker measurements, questionnaire responses, household purchasing behaviour, and local food environment data. By synthesizing these heterogeneous data streams, AI systems can generate increasingly personalized dietary recommendations. Agentic AI extends this paradigm by continuously evaluating data quality, mitigating bias, incorporating newly available evidence, adapting to changing user preferences and health status, and coordinating across multiple information sources. This iterative learning framework enables more robust, equitable, and context-aware nutritional guidance while supporting improvements in individual care and, potentially, population health.

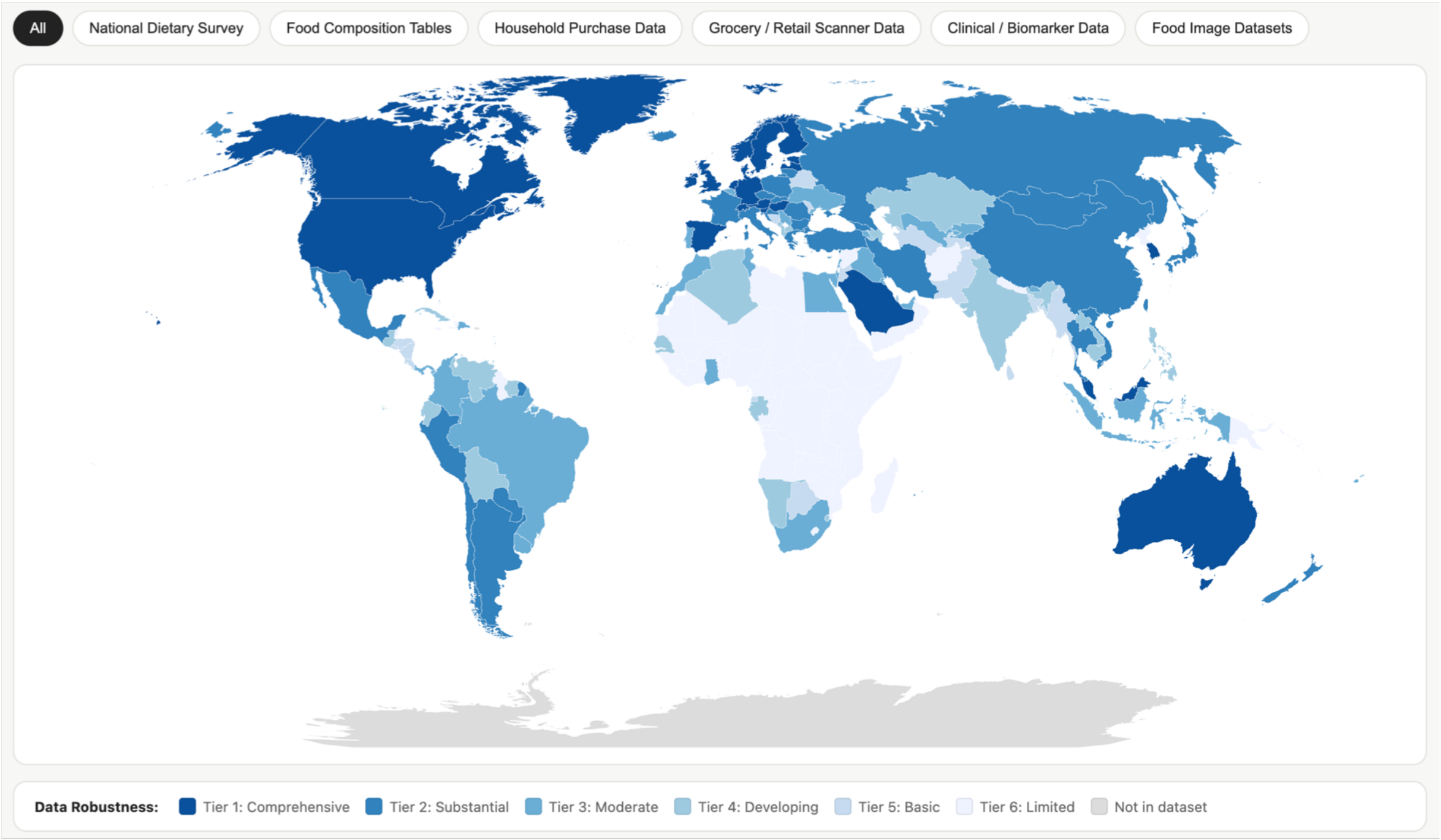

**Figure 4 | Global landscape of nutritional data availability.** Screenshot of the interactive web application summarizing the availability of nutrition-related datasets across countries. The resource includes six major data domains: national dietary surveys, food composition tables, household purchasing data, grocery and retail scanner data, clinical and biomarker data, and food image datasets. Countries are classified into six tiers according to both data availability and internet accessibility: **Comprehensive**, six data sources and >90% internet access; **Substantial**, ≥5 data sources and >80% internet access; **Moderate**, ≥4 data sources and >70% internet access; **Developing**, ≥3 data sources and >60% internet access; **Basic**, ≥2 data sources and >50% internet access; and **Limited**, 0–1 data sources or <50% internet access regardless of data availability. Countries shown in light grey are not covered by the current dataset.

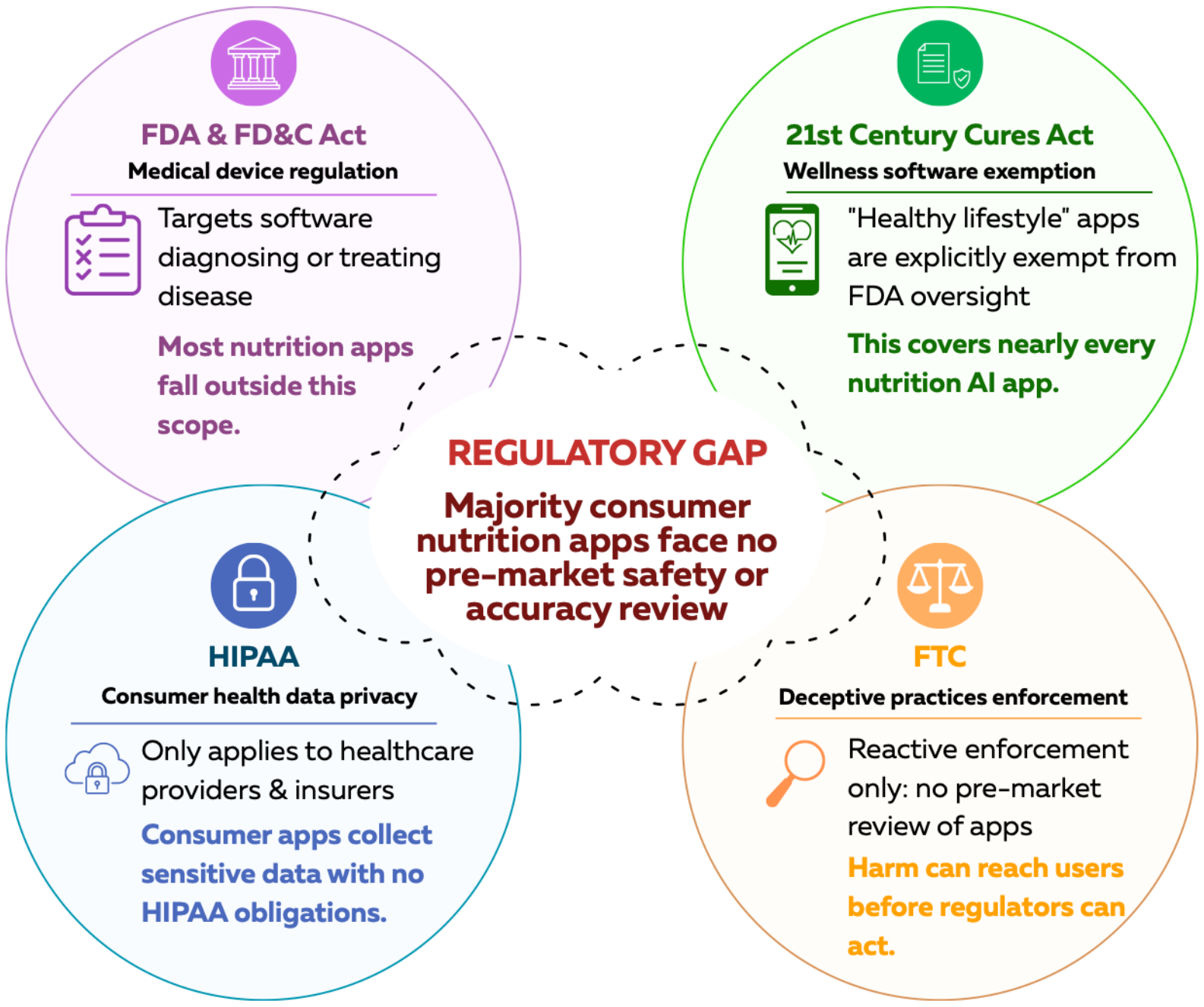

**Figure 5 | Regulatory landscape for AI-enabled nutrition applications.** Current regulatory frameworks have not fully kept pace with the rapid evolution of AI-enabled dietary applications, leaving many tools within a regulatory grey zone. The figure highlights key challenges related to data privacy, transparency, clinical validation, algorithmic bias, accountability, interoperability, and oversight, while contrasting the regulatory requirements applied to general wellness applications, medical devices, and emerging AI-driven nutrition platforms. It also outlines opportunities for harmonized governance frameworks to support the safe, equitable, and responsible deployment of AI in nutritional care.

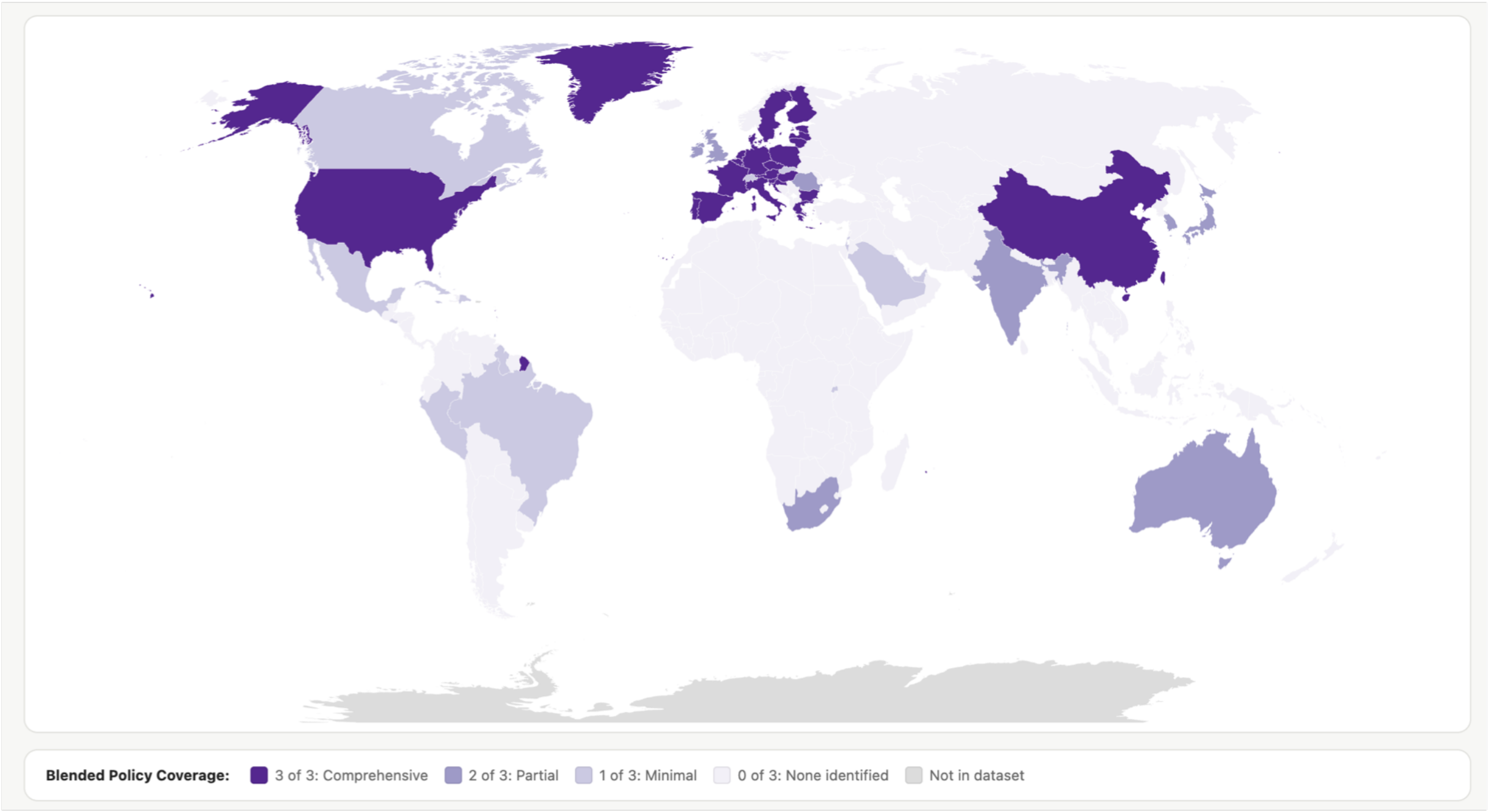

**Figure 6 | Global heterogeneity in data protection frameworks.** Overview of the geographic variation in data protection regulations relevant to AI-enabled nutrition technologies. Regulatory approaches differ substantially across regions and, in some cases, within individual countries, as exemplified by the state-level variability in the United States. This fragmented landscape creates challenges for the development, validation, deployment, and international scalability of AI-driven nutritional systems that rely on sensitive personal health and lifestyle data.